\documentclass[paper]{JFM-FLM_Au}
\makeatletter
\providecommand{\headerps@out}[1]{}
\renewcommand{\oddfooterflagdefns}[1]{\hbox to\textwidth{\hfill\cppagefont\thepage}}
\renewcommand{\evenfooterflagdefns}[1]{\hbox to\textwidth{\cppagefont\thepage\hfill}}
\makeatother
\usepackage[utf8]{inputenc}
\usepackage[T1]{fontenc}
\usepackage{placeins}

\hypersetup{citecolor=black}

\lefttitle{G. Wang and others}
\righttitle{Impact dynamics of particle suspension droplets}
\title{Impact dynamics of particle suspension droplets on nonwetting surfaces: a mesoscopic study}
\author{Geng Wang\aff{1,2,3}, Junyu Yang\aff{4}, Timan Lei\aff{5}, Jin Chen\aff{2}, Kai Li\aff{6,1,3} \and Kai H. Luo\aff{2}}
\affiliation{\aff{1}National Microgravity Laboratory, Institute of Mechanics, Chinese Academy of Sciences, Beijing 100190, China
\aff{2}Department of Mechanical Engineering, University College London, Torrington Place, London WC1E 7JE, UK
\aff{3}School of Engineering Science, University of Chinese Academy of Sciences, Beijing 100049, China
\aff{4}Institute for Multiscale Thermofluids, School of Engineering, The University of Edinburgh, Edinburgh, EH9 3FD, UK
\aff{5}Chair of Building Physics, Department of Mechanical and Process Engineering, ETH Z\"urich (Swiss Federal Institute of Technology in Z\"urich), Z\"urich 8092, Switzerland
\aff{6}School of Fundamental Physics and Mathematical Sciences, Hangzhou Institute for Advanced Study, UCAS, Hangzhou, 310024, China}
\corresau{Kai Li, \email{likai@imech.ac.cn}; Kai H. Luo, \email{k.luo@ucl.ac.uk}}
\makeatletter
\let\jfmOriginalHeadings\ps@headings
\def\ps@headings{\jfmOriginalHeadings
  \def\@oddfoot{\hbox to\textwidth{\hfill\cppagefont\thepage}}
  \def\@evenfoot{\hbox to\textwidth{\cppagefont\thepage\hfill}}}
\makeatother
\usepackage{etoolbox}
\makeatletter
\def\ps@titlepage{\leftskip\z@\let\@mkboth\@gobbletwo
  \def\@oddhead{\hbox to\textwidth{\@j@urnal\hfill}}
  \let\@evenhead\@oddhead
  \def\@oddfoot{\hbox to\textwidth{\hfill\cppagefont\thepage}}
  \def\@evenfoot{\hbox to\textwidth{\cppagefont\thepage\hfill}}
  \def\sectionmark##1{}\def\subsectionmark##1{}}
\patchcmd{\@maketitle}{\vspace*{10\p@}\addvspace{4.6pc}}{\vspace*{10\p@}}{}{\PackageError{manuscript}{Title spacing patch failed}{}}
\patchcmd{\@maketitle}{(Received xx; revised xx; accepted xx)\hfill}{}{}{\PackageError{manuscript}{History placeholder patch failed}{}}
\makeatother
\begin{document}
\maketitle
\begin{abstract}
Controlling the impact of particle suspension droplets on a substrate is essential for applications such as inkjet printing, additive manufacturing, and surface cleaning, yet how microscopic interactions among particles determine macroscopic behaviours of suspension droplets remains poorly understood. Here, we develop a coupled lattice Boltzmann and discrete element model that accounts for hydrodynamic, capillary and frictional interactions. We numerically investigate the impact dynamics of suspension droplets containing particle clusters on nonwetting surfaces. We show that varying particle volume fraction, initial gaps, and contact friction enables control of droplet impact outcomes, including bouncing, fast bouncing (with liquid contact times as short as 0.20 times the inertial--capillary timescale), and deposition (on a nonwetting surface with a contact angle of 150\ensuremath{^\circ}). We find that small gaps strengthen normal contact loading, whereas increasing friction raises tangential loading towards saturation, promoting elastic energy storage and collective recoil. By quantifying the competition between elastic recovery and mechanical energy losses, we derive criteria distinguishing the three impact outcomes. An effective spring and damper model is further proposed to describe how particle arrangement changes collective recoil. Our findings may guide the design of suspension formulations for controlled deposition on nonwetting surfaces and rapid liquid detachment.
\end{abstract}

\section{Introduction}

The impact of suspension droplets on solid surfaces is common in engineering applications and natural environments \citep{Josserand2016,Grishaev2017}, including the deposition of suspension inks during inkjet printing and additive manufacturing \citep{Lohse2021,Derby2010}, as well as the removal and transport of surface particulate matter by impacting droplets \citep{Lo2026,Joung2015}. Compared with the impact of droplets of pure fluids, the impingement of particle-laden droplets introduces complex interactions among the particles, the solid surface and the fluid \citep{Stickel2005,Seto2013,JOSEPH2001}. At the particle scale, fluid drag and interfacial deformation influence the motion of particles \citep{Naga2026,Grishaev2017,Supakar2017}, while normal contact compression, tangential deformation and frictional sliding affect the storage and dissipation of mechanical energy within the particle cluster \citep{Becker2008,Cundall1979}. At the macroscopic scale, these interactions affect rheological responses that depend on particle concentration and arrangement, including shear thickening \citep{Hsu2018,Seto2013} and transient solid behaviour induced by jamming \citep{Waitukaitis2012,Han2016}. These mechanical and rheological responses across scales lead to distinct droplet impact outcomes under different impact conditions, ranging from suppressed rebound and arrested spreading \citep{Boyer2016,Hao2016} to elastic rebound driven by particle recoil \citep{Schaarsberg2016,Li2024}. Currently, a central challenge is to establish a link between microscopic particle interactions and macroscopic droplet impact outcomes, thereby enabling controlled rebound behaviour.

Previous studies on particle suspension droplet impingement have shown that particle interactions can either suppress droplet detachment or promote elastic rebound. Increasing the particle concentration can suppress rebound from nonwetting surfaces by enhancing internal viscous dissipation or promoting contact line pinning caused by particle deposition \citep{Hao2016,Li2021}. On the other hand, dense suspension droplets can exhibit arrested spreading and localised solidification during impact, displaying transient solid behaviour distinct from that of pure droplets \citep{Shah2022,Boyer2016}. In dense particle suspensions, increasing the liquid viscosity can promote collective rebound, which can be explained by the restriction of particle rearrangement and stabilisation of the particle cluster \citep{Schaarsberg2016}. In summary, existing studies suggest that particle dynamics affect elastic energy storage and mechanical energy losses during droplet impingement, ultimately altering droplet impact outcomes \citep{Schaarsberg2016,Li2024}. However, a quantitative understanding of these transient energy transfer processes and the associated balance of forces is still lacking, which is a major obstacle to establishing a unified framework linking particle interactions, energy conversion and droplet impact outcomes.

Recent advances in particle synthesis and suspension preparation allow active control over particle surface roughness \citep{Hsu2018} and suspension concentration \citep{Naveenkumar2024}. Developments in the area of microfluidics enable interparticle spacing to be tuned in assembled structures \citep{Macfarlane2011} and microfluidic flows \citep{Lee2010}. Building on these advances, understanding how particle interactions affect energy transfer during impact could enable predictable control of droplet impact outcomes through precise control of particle structure, extending the applications of suspension droplets in material deposition and rapid detachment. To this end, the central question addressed in this study is how particle structure and contact properties determine the rebound mechanism and contact time of suspension droplets by altering energy storage, release and dissipation during impact.

In this study, we extend the coupled discrete element (DEM) and lattice Boltzmann (LB) method developed in our previous work \citep{Yang2026,Naga2026} to droplets containing dense particle clusters. Compared with approaches that treat the suspension as an effective continuum \citep{Plaud2024}, or simplified particle models that do not explicitly account for tangential contact friction \citep{Schaarsberg2016}, this model explicitly resolves particle motion while accounting for capillary forces, hydrodynamic interactions, normal elastic contact forces and tangential frictional forces. The model is extended to account for liquid volume conservation and capillary force balance between the fluid and particles during the deformation and rearrangement of dense particle clusters. Using this method, we directly quantify transient particle forces and contact elastic energy, systematically examine the effects of particle structure and contact properties and reveal how competition between elastic energy storage and mechanical energy losses determines impact outcomes. These results provide a physical basis for controlling droplet deposition and rebound through the design of particle structure and contact properties.

\section{Numerical methods and setup}

\subsection{Model description}

{
To simulate the impact of droplets containing particles on a nonwetting wall, we extend our previously developed coupled lattice Boltzmann-discrete element model for multiphase flows \citep{Yang2026,Naga2026} to droplets containing dense particle clusters. The main governing equations are introduced below. Details of the numerical implementation are provided in Supplementary Note S1. Comparisons with experiments and the simulation setup are presented in \S\S 2.2 and 2.3, respectively.
\par}

{
We use a phase field model to describe the liquid and gas, distinguished by the order parameter \(\phi\). The incompressible fluid motion satisfies:
\par}

{
\begin{equation}
\begin{aligned}
\nabla\cdot\boldsymbol{u}&=0,\\
\rho(\partial_t\boldsymbol{u}+\boldsymbol{u}\cdot\nabla\boldsymbol{u})
&=-\nabla p+\nabla\cdot[\eta(\nabla\boldsymbol{u}+\nabla\boldsymbol{u}^{\mathsf T})]\\
&\quad+\nabla\cdot\boldsymbol{\Sigma}^{\sigma}+\rho\boldsymbol{g}_{\mathrm{acc}}.
\end{aligned}
\label{eq:2.1}
\end{equation}
\par}

{
\noindent
Here, \(\boldsymbol{u}\) is the velocity, \(p\) is the pressure, \(\rho\) is the density, \(\eta\) is the dynamic viscosity and \(\boldsymbol{g}_{\mathrm{acc}}\) is the gravitational acceleration. The density and dynamic viscosity vary across the interface according to the local phase fraction. The phase field evolves according to the conservative Allen--Cahn equation \citep{Ren2016}:
\par}

{
\begin{equation}
\partial_{t}\phi + \nabla \cdot \left( \phi\boldsymbol{u} \right) = \nabla \cdot \left\lbrack M_{\phi}\left( \nabla\phi - \frac{4\phi(1 - \phi)}{W}\boldsymbol{n} \right) \right\rbrack,\qquad\boldsymbol{n} = \frac{\nabla\phi}{|\nabla\phi|},
\label{eq:2.2}
\end{equation}
\par}

{
\noindent
where \(M_{\phi}\) is the phase mobility and \(W\) is the diffuse interface thickness. Two distribution functions on a D3Q19 lattice solve the momentum and phase equations using multiple relaxation times. To ensure equal and opposite capillary forces on the fluid and the adjacent solid, we calculate both from the same capillary stress \citep{Zhang2021}:
\par}

{
\begin{equation}
\boldsymbol{\Sigma}^{\sigma} = \kappa_{\phi}\left( |\nabla\phi|^{2}\boldsymbol{I} - \nabla\phi \otimes \nabla\phi \right),\qquad\kappa_{\phi} = \frac{3\sigma W}{2},
\label{eq:2.3}
\end{equation}
\par}

{
\noindent
where \(\sigma\) denotes the surface tension. The capillary force on a particle and the opposite reaction on the fluid are computed from the same discretised stress, ensuring equal and opposite force exchange. The prescribed contact angles on the particle surfaces and the wall are imposed through a wetting boundary condition based on surface energy \citep{Fakhari2017}.
\par}

{
Particle motion is governed by the Newton--Euler equations:
\par}

{
\begin{equation}
\begin{aligned}
m_{i}\frac{d\boldsymbol{U}_{i}}{dt} &= \boldsymbol{F}_{i}^{h} + \boldsymbol{F}_{i}^{\sigma} + \boldsymbol{F}_{i}^{c} + m_{i}\boldsymbol{g}_{\mathrm{acc}}, \\
I_{i}\frac{d\boldsymbol{\Omega}_{i}}{dt} &= \boldsymbol{T}_{i}^{h} + \boldsymbol{T}_{i}^{\sigma} + \boldsymbol{T}_{i}^{c},
\end{aligned}
\label{eq:2.4}
\end{equation}
\par}

{
\noindent
where \(m_{i}\), \(I_{i}\), \(\boldsymbol{U}_{i}\) and \(\boldsymbol{\Omega}_{i}\) are the particle mass, moment of inertia, translational velocity and angular velocity, respectively. The superscripts \(h\), \(\sigma\) and \(c\) identify hydrodynamic, capillary and contact contributions. Particle contacts are described by normal and tangential elastic springs with stiffnesses \(k_{\mathrm{n}}\) and \(k_{\mathrm{t}}\), respectively, with the tangential force limited by Coulomb friction with coefficient \(\mu\) \citep{Becker2008,Naga2026}.
\par}

{
In our model, to resolve hydrodynamic interactions within dense particle clusters, curved particle surfaces are treated using interpolated boundary conditions \citep{Mei1999}, with a correction to the distribution function to balance the mass change introduced by interpolation \citep{Fei2023}. When a narrow gap lacks the additional fluid node required for interpolation, a single node boundary scheme is used \citep{Zhao2017,Zhao2019}. During particle evolution, newly exposed fluid nodes are reconstructed using the neighbouring fluid state and local particle surface velocity \citep{Fei2023}. To compensate for phase volume changes caused by moving particles, we account for contributions from covered nodes, newly exposed nodes and boundary transport, and redistribute the resulting net correction over the liquid--gas interface. The numerical model is validated using droplet impact on a stationary particle, a sphere crossing a liquid surface, submerged sedimentation and the transition from sliding to rolling. Comparisons with experimental measurements and analytical solutions are presented in \S 2.2 and Supplementary Note S2.
\par}

\subsection{Comparison with experiments}

{
To validate the coupled LB--DEM method, we compare our simulation results with experimental measurements for droplet impact onto a particle and sphere entry through a liquid surface. We first consider a droplet impacting a steel sphere resting on a nonwetting substrate and compare our results with the experiments of \citet{Lo2026}. To match the experimental conditions, we set the liquid and particle densities to \(997\) and \(7800\,\mathrm{kg}\,\mathrm{m}^{- 3}\), respectively. In this validation, the liquid surface tension is \(0.072\,\mathrm{N}\,\mathrm{m}^{- 1}\), the liquid viscosity is \(2.5\,\mathrm{mPa}\,\mathrm{s}\), and the contact angles on the particle and wall are \(55^{\circ}\) and \(154^{\circ}\), respectively. Figure 1a shows the evolution of the particle rise height \(H_{j} = z_{\mathrm{p}}(t) - z_{\mathrm{p}}(0)\) at an impact velocity of \(0.34\,\mathrm{m}\,\mathrm{s}^{- 1}\), with droplet and particle diameters of \(2.1\) and \(0.7\,\mathrm{mm}\), respectively. Our simulation agrees well with the experiments, particularly in the maximum particle height and the subsequent descent, for which it shows closer agreement than the previous simulation. The main deviation occurs during particle lift off, where both our simulation and the previous simulation predict an earlier rise than observed experimentally. This may partly reflect a difference in time reference between experiments and simulations.
\par}

{
We then compare the droplet and particle evolution under different impact velocities, as shown in figures 1b--d. In figures 1b and c, the droplet and particle diameters are \(2.1\) and \(1.1\,\mathrm{mm}\), respectively. At the lower impact velocity of \(0.18\,\mathrm{m}\,\mathrm{s}^{- 1}\) (figure 1b), the droplet wets the particle after impact without appreciable particle lift off, in agreement with the experiment. At the higher impact velocity of \(0.50\,\mathrm{m}\,\mathrm{s}^{- 1}\) (figure 1c), the droplet wets the particle, impacts the nonwetting wall and subsequently lifts the particle. At the highest impact velocity of \(0.62\,\mathrm{m}\,\mathrm{s}^{- 1}\) (figure 1d), the droplet and particle diameters are \(2.2\) and \(1.1\,\mathrm{mm}\), respectively. As in figure 1c, the droplet initially lifts the particle. It then separates from the particle and continues moving upwards under inertia, while the particle falls under gravity.
\par}

\begin{figure}[!htb]
\centering
\includegraphics[width=\linewidth,height=.76\textheight,keepaspectratio]{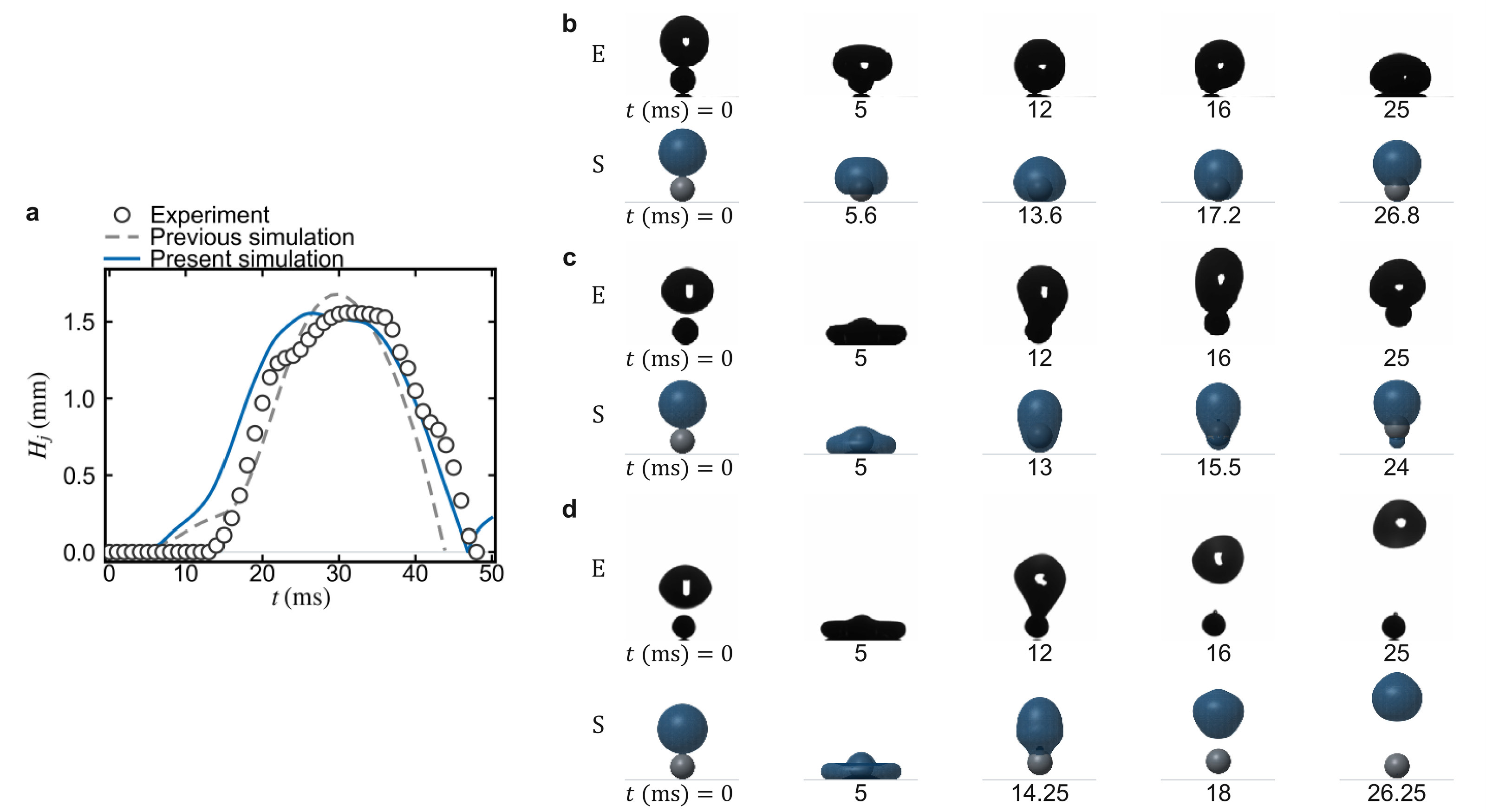}
\caption{Droplet impact onto a particle resting on a nonwetting substrate. (a) Particle rise \(H_{j}\) compared with the experiments and published numerical results of \citet{Lo2026}. Circles denote experiments, the grey dashed curve denotes the previous two dimensional simulation, and the blue curve denotes the present three dimensional simulation. (b--d) Experimental and numerical sequences showing droplet--particle attachment without lift off, joint lift off, and separation after lift off, respectively. E and S denote experiment and simulation. Experimental images are from \citet{Lo2026}.}
\label{fig:1}
\end{figure}

{
We next consider a sphere entering water or silicone oil and compare our simulations with the experiments of \citet{Lee2008,Lee2011} (figure 2). For the water entry case, the sphere radius, density, initial velocity and contact angle are \(0.87\,\mathrm{mm}\), \(1990\,\mathrm{kg}\,\mathrm{m}^{- 3}\), \(0.73\,\mathrm{m}\,\mathrm{s}^{- 1}\) and \(154^{\circ}\), respectively. In the simulation, the liquid density, viscosity and surface tension are set to \(998\,\mathrm{kg}\,\mathrm{m}^{- 3}\), \(4\,\mathrm{mPa}\,\mathrm{s}\) and \(0.0728\,\mathrm{N}\,\mathrm{m}^{- 1}\), respectively. For the silicone oil entry case, the sphere radius and density are \(0.75\,\mathrm{mm}\) and \(15000\,\mathrm{kg}\,\mathrm{m}^{- 3}\), respectively, and the liquid density, viscosity and surface tension are \(968\,\mathrm{kg}\,\mathrm{m}^{- 3}\), \(1.06\,\mathrm{Pa}\,\mathrm{s}\) and \(0.0211\,\mathrm{N}\,\mathrm{m}^{- 1}\), respectively. For the oil entry case, we set the initial sphere velocity to \(0.05548\,\mathrm{m}\,\mathrm{s}^{- 1}\) and the contact angle to \(21^{\circ}\) before \(50\,\mathrm{ms}\) and \(145^{\circ}\) thereafter to account for the change in contact angle during entry \citep{Lee2011}. As shown in figure 2a, the simulated sphere evolution agrees with the measured downward motion for all cases. The qualitative comparison in figure 2b also captures the interface deformation, liquid neck formation and subsequent detachment during sphere entry into silicone oil (figure 2b).
\par}

\begin{figure}[!htb]
\centering
\includegraphics[width=\linewidth,height=.76\textheight,keepaspectratio,trim=0bp 34.800bp 0bp 20.640bp,clip]{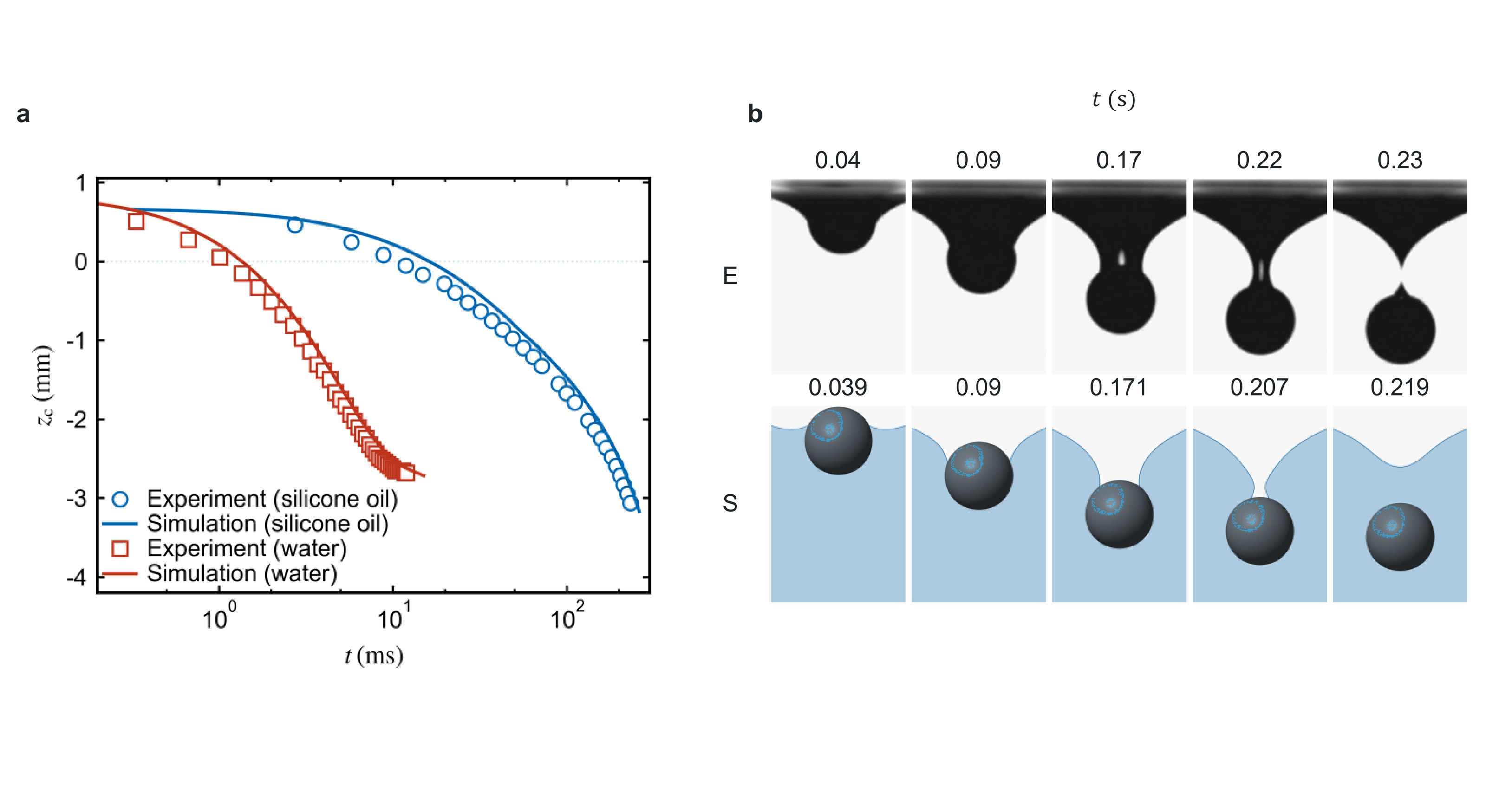}
\caption{Sphere entry into water and silicone oil. (a) Sphere centre height \(z_{c}\) relative to the undisturbed liquid surface as a function of time. Symbols denote experiments and solid curves denote simulations. Water and silicone oil measurements are from \citet{Lee2008} and \citet{Lee2011}, respectively. (b) Experimental and numerical interface evolution during entry into silicone oil \citep{Lee2011}. E and S denote experiment and simulation; the respective times are shown above each row.}
\label{fig:2}
\end{figure}

In addition to the comparisons with experiments above, we also conduct benchmark tests of particle dynamics. The results for submerged sphere settling and the transition from sliding to rolling are presented in Supplementary Note S2 (figure S5).

\subsection{Problem description}

{
To investigate the impact dynamics of particle suspension droplets on a solid wall (figure 3a), we perform three-dimensional numerical simulations and systematically examine the effects of the initial solid volume fraction \(\Phi_{0}\), the initial average gap between neighbouring particles \(g\), and the contact friction coefficient \(\mu\). In the following cases, the continuous phase is a Newtonian liquid with density \(\rho_{\mathrm{l}} = 930\,\text{kg\,}\text{m}^{\text{-3}}\), dynamic viscosity \(\eta_{\mathrm{l}} = 10\,\text{mPa\,s}\), and surface tension between the liquid and gas \(\sigma = 20\,\text{mN\,}\text{m}^{\text{-1}}\). In this work, we focus on hydrophilic particles and a nonwetting wall. The liquid contact angles on the particle surfaces and the wall are set to \(30^{\circ}\) and \(150^{\circ}\), respectively. Initially, the droplet contains a cluster of monodisperse spherical particles located at the droplet's centre of mass, with the particle radius \(a\) ranging from 36.5 to 50.0\,\ensuremath{\mu}m. The initial solid volume fraction, defined relative to the entire droplet, ranges from 0.050 to 0.520. To examine frictional interactions between particles, we focus on dense particle arrangements, with the spacing within the initial particle cluster (\(g\)) ranging from \(5 \times 10^{- 4}\) to \(0.5\). Here, \(g\) is defined as the mean initial gap between the surfaces of nearest neighbour particles, normalised by the particle diameter \(d = 2a\). We first consider an initial face centred cubic (FCC) arrangement, as illustrated in figure 3b.
\par}

{
Unless otherwise specified, we use an initial droplet radius \(R_{0} = 0.5\,\text{mm}\) and an impact velocity \(V_{0} = 1\,\text{m\,}\text{s}^{\text{-1}}\), and the corresponding Weber and Reynolds numbers are \(\text{We} = 2\rho_{\mathrm{l}}V_{0}^{2}R_{0}/\sigma = 46.5\) and \(\text{Re} = 2\rho_{\mathrm{l}}V_{0}R_{0}/\eta_{\mathrm{l}} = 93\). In the following, time is normalised by the inertial capillary timescale \(T_{\mathrm{cap}}=(\rho_{\mathrm{l}}R_0^3/\sigma)^{1/2}\). Here, \(t = 0\) corresponds to the instant of droplet release and the liquid contact time \(t_{\mathrm{c,l}}\) is measured from the first contact between the liquid and wall to complete detachment of the liquid from the wall. Within each simulation, all particles have the same radius, and both the liquid and particles initially move towards the wall. The other physical properties and contact parameters are listed in table 1. In our simulations, we use a uniform Cartesian grid of \(240\times240\times240\) nodes, with a grid spacing of \(\Delta x=R_0/60\approx8.33\,\text{\textmu m}\). On an NVIDIA RTX 5090 GPU, a typical case requires approximately 5 h of wall time.
\par}

\begin{figure}[!htb]
\centering
\includegraphics[width=\linewidth,height=.76\textheight,keepaspectratio]{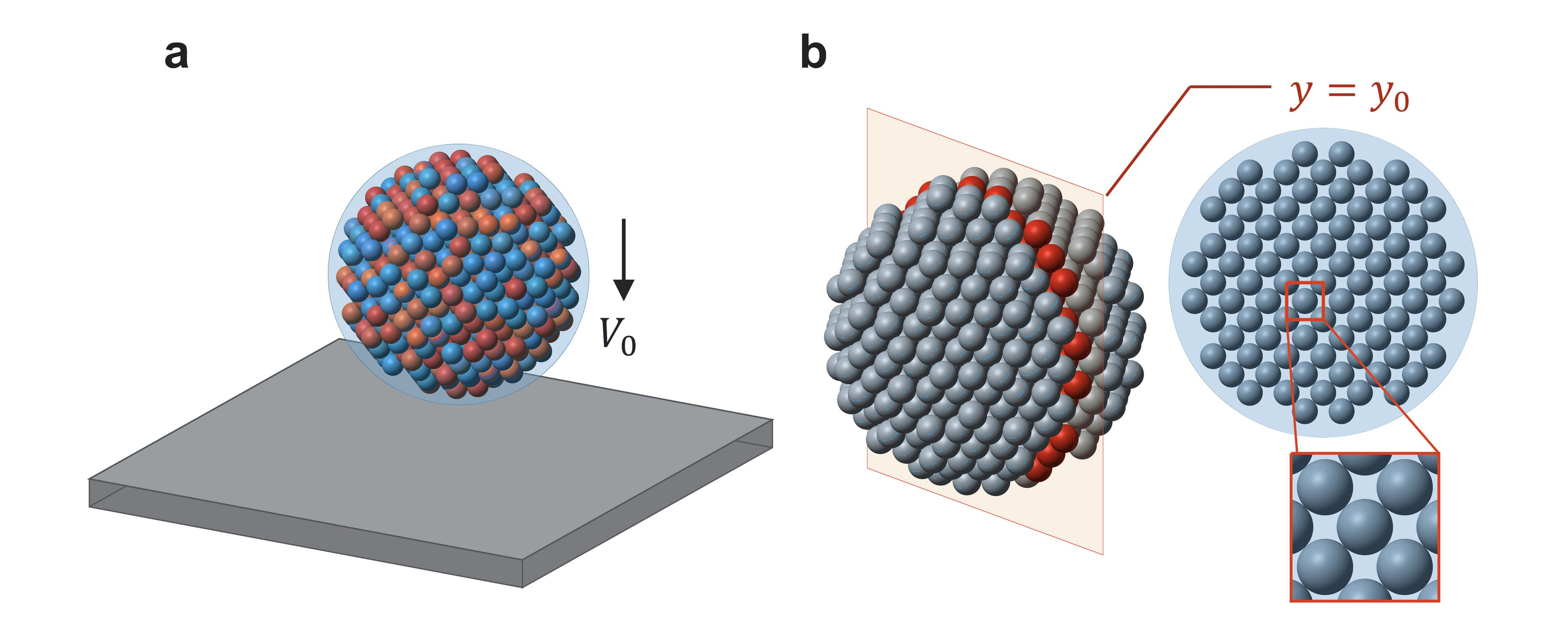}
\caption{{Initial droplet and particle arrangement. (a)} Configuration of a droplet containing particles impacting the wall at velocity \(V_{0}\). {(b)} Three-dimensional view of the initial face centred cubic (FCC) particle arrangement and an enlarged view of its central plane.}
\label{fig:3}
\end{figure}

\begin{table}
\centering
{
\begin{tabular}{ll}
\toprule
Initial droplet radius, \(R_{0}\) & \(0.5\,\mathrm{mm}\) \\
Impact speed, \(V_{0}\) & \(1\,\mathrm{m}\,\mathrm{s}^{- 1}\) \\
Liquid density, \(\rho_{\mathrm{l}}\) & \(930\,\mathrm{kg}\,\mathrm{m}^{- 3}\) \\
Gas density, \(\rho_{\mathrm{g}}\) & \(1.2\,\mathrm{kg}\,\mathrm{m}^{- 3}\) \\
Particle density, \(\rho_{\mathrm{p}}\) & \(939.3\,\mathrm{kg}\,\mathrm{m}^{- 3}\) \\
Liquid dynamic viscosity, \(\eta_{\mathrm{l}}\) & \(0.010\,\mathrm{Pa}\,\mathrm{s}\) \\
Gas dynamic viscosity, \(\eta_{\mathrm{g}}\) & \(1.85 \times 10^{-5}\,\mathrm{Pa}\,\mathrm{s}\) \\
Surface tension, \(\sigma\) & \(0.020\,\mathrm{N}\,\mathrm{m}^{- 1}\) \\
Particle and wall contact angles & \(30^{\circ}\) and \(150^{\circ}\) \\
Gravitational acceleration & \(9.81\,\mathrm{m}\,\mathrm{s}^{- 2}\) \\
Normal and tangential stiffnesses & \(78.4\) and \(1.96\,\mathrm{N}\,\mathrm{m}^{- 1}\) \\
\bottomrule
\end{tabular}}
\caption{Physical properties and contact parameters used in the FCC simulations.}
\label{tab:parameters}
\end{table}

\section{Results}

\subsection{Impact regimes}

As shown in figures 4a--d, varying \(\Phi_{0}\), \(g\) and \(\mu\) produces three distinct impact responses: fast bouncing, bouncing, and deposition (movie 1). The evolution of contact elastic energy, contact forces and mean vertical particle velocity for the three representative cases in figure 4a--c is shown in figure S1. For \(\Phi_{0} = 0.520\), \(g = 5 \times 10^{- 4}\), and \(\mu = 0.8\), the droplet undergoes limited compression before rapidly detaching from the wall, with \(t_{\mathrm{c,l}}\) of approximately \(0.20T_{\mathrm{cap}}\) (figure 4a). For this case, the small particle gaps and large friction restrict relative sliding between particles, allowing the particle cluster to maintain a relatively compact structure during impact. Part of the impact kinetic energy is stored as elastic potential energy in the normal and tangential contact deformations. Its subsequent rapid release promotes the upward recoil of the particle cluster, which couples to the surrounding liquid and enables early droplet detachment before spreading and capillary retraction \citep{Schaarsberg2016}. This mechanism resembles the rebound reported for droplets encapsulating a single particle \citep{Li2024} and jammed colloidal drops \citep{Shah2022}.

Keeping \(\Phi_{0}\) and \(\mu\) unchanged, increasing the gap to \(g = 0.05\) leads to particle cluster compression followed by slow shape recovery after impact. The droplet remains on the plate without rebounding (figure 4b and movie 2). A similar deposition response occurs at a smaller friction coefficient \(\mu = 10^{- 4}\) (figure 4d and movie 3). We attribute the absence of rebound to reduced recoverable elastic energy and its less efficient conversion into collective upward motion. Larger gaps allow greater relative displacement before particles come into contact, whereas a smaller friction coefficient weakens the tangential constraints at particle contacts, facilitating sliding and rearrangement \citep{Becker2008,Cundall1979}. The persistence of the deformed state is similar to the impact behaviour previously reported for concentrated suspension droplets \citep{Bertola2015}.

\begin{figure}[!htb]
\centering
\includegraphics[width=\linewidth,height=.76\textheight,keepaspectratio]{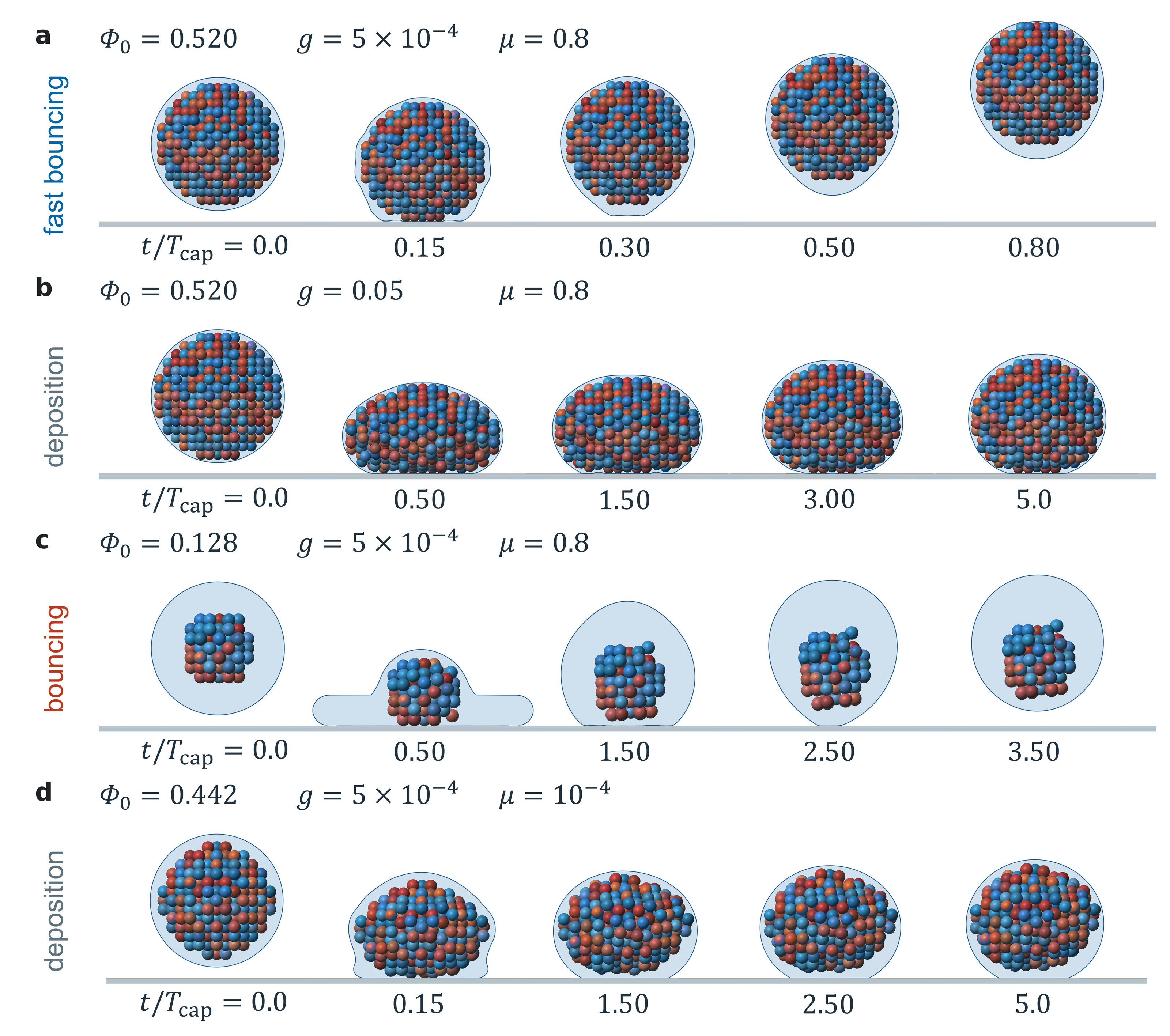}
\caption{Representative impact evolution on a nonwetting wall. {(a--d)} Representative evolution showing fast bouncing (\(\Phi_{0} = 0.520\), \(g = 5 \times 10^{- 4}\), \(\mu = 0.8\)), deposition (\(\Phi_{0} = 0.520\), \(g = 0.05\), \(\mu = 0.8\)), bouncing (\(\Phi_{0} = 0.128\), \(g = 5 \times 10^{- 4}\), \(\mu = 0.8\)), and deposition at reduced friction (\(\Phi_{0} = 0.442\), \(g = 5 \times 10^{- 4}\), \(\mu = 10^{- 4}\)), respectively. The blue envelope denotes the liquid, and particle colours distinguish particle identities.}
\label{fig:4}
\end{figure}

For the case with \(\Phi_{0} = 0.128\), the droplet undergoes pronounced spreading and retraction before detaching from the wall, with \(t_{\mathrm{c,l}}\) of approximately \(2.9T_{\mathrm{cap}}\) (figure 4c). This behaviour resembles the response reported for droplets encapsulating a single particle at low solid volume fractions, where liquid motion dominates \citep{Li2024,Saito2025}. In the present case, the smaller particle cluster reduces the direct contribution to collective droplet motion, and droplet detachment occurs primarily through capillary retraction following spreading. We then perform 115 simulations with \(g\) ranging from \(5\times10^{-4}\) to \(0.5\) and \(\mu\) ranging from \(10^{-4}\) to \(0.8\). The corresponding regime maps in the \(\Phi_{0}\)--\(g\) and \(\Phi_{0}\)--\(\mu\) planes are shown in figure 5. The transition criteria used for the curves are derived in \S 3.3.

\begin{figure}[!tb]
\centering
\includegraphics[width=\linewidth,height=.76\textheight,keepaspectratio,trim=0bp 23.040bp 0bp 4.440bp,clip]{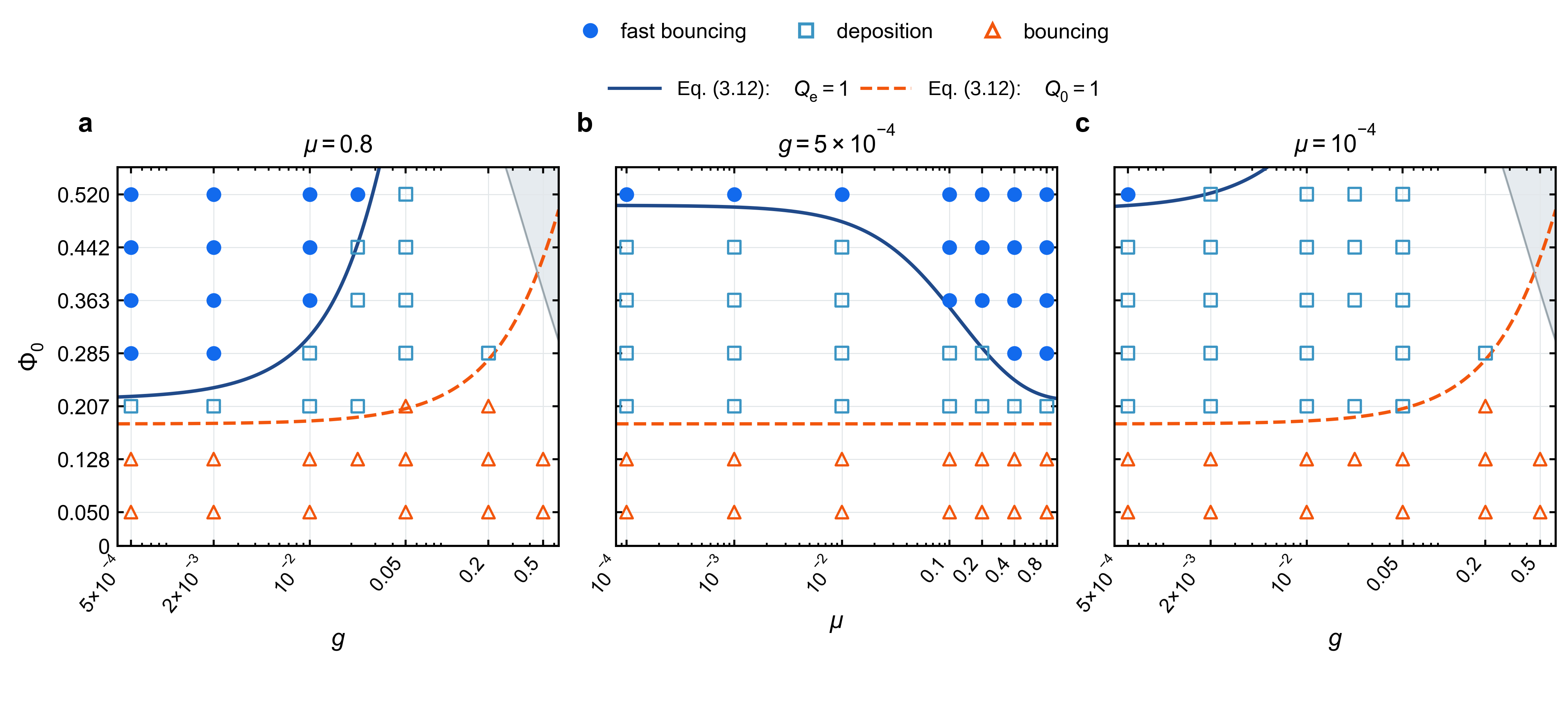}
\caption{Impact regime maps for droplets with an initial FCC particle arrangement. (a) \(\Phi_0\)--\(g\) map at \(\mu=0.8\), (b) \(\Phi_0\)--\(\mu\) map at \(g=5\times10^{-4}\), and (c) \(\Phi_0\)--\(g\) map at \(\mu=10^{-4}\). Blue circles, light blue squares and open orange triangles denote fast bouncing, deposition and bouncing, respectively. Solid blue and dashed orange curves show \(Q_{\mathrm e}=1\) and \(Q_0=1\) from (3.12), respectively. Grey shading indicates the geometric limit for constructing the initial particle arrangements.}
\label{fig:5}
\end{figure}

\subsection{Contact energy storage and force responses}

To further elucidate the energy transfer processes underlying different impact outcomes, we first quantify the peak contact elastic energy (\(E_{c\text{,peak}}\)) during droplet impact and the mechanical energy loss (\(D_{\text{coupling}}\)) during elastic unloading, both normalised by \(E_{0}\). The instantaneous contact elastic energy \(E_{c} = E_{n} + E_{t}\) includes normal and tangential elastic contributions. \(D_{\text{coupling}}\) is evaluated from the energy balance between the fluid and particles over the unloading interval, which begins at the instant of peak contact elastic energy \((t_{E})\), and ends when \(E_{c}\) first decreases to 0. Here, \(E_{0}\) is the initial total kinetic energy of the fluid and particles.

\begin{figure}[!htb]
\centering
\includegraphics[width=\linewidth,height=.76\textheight,keepaspectratio]{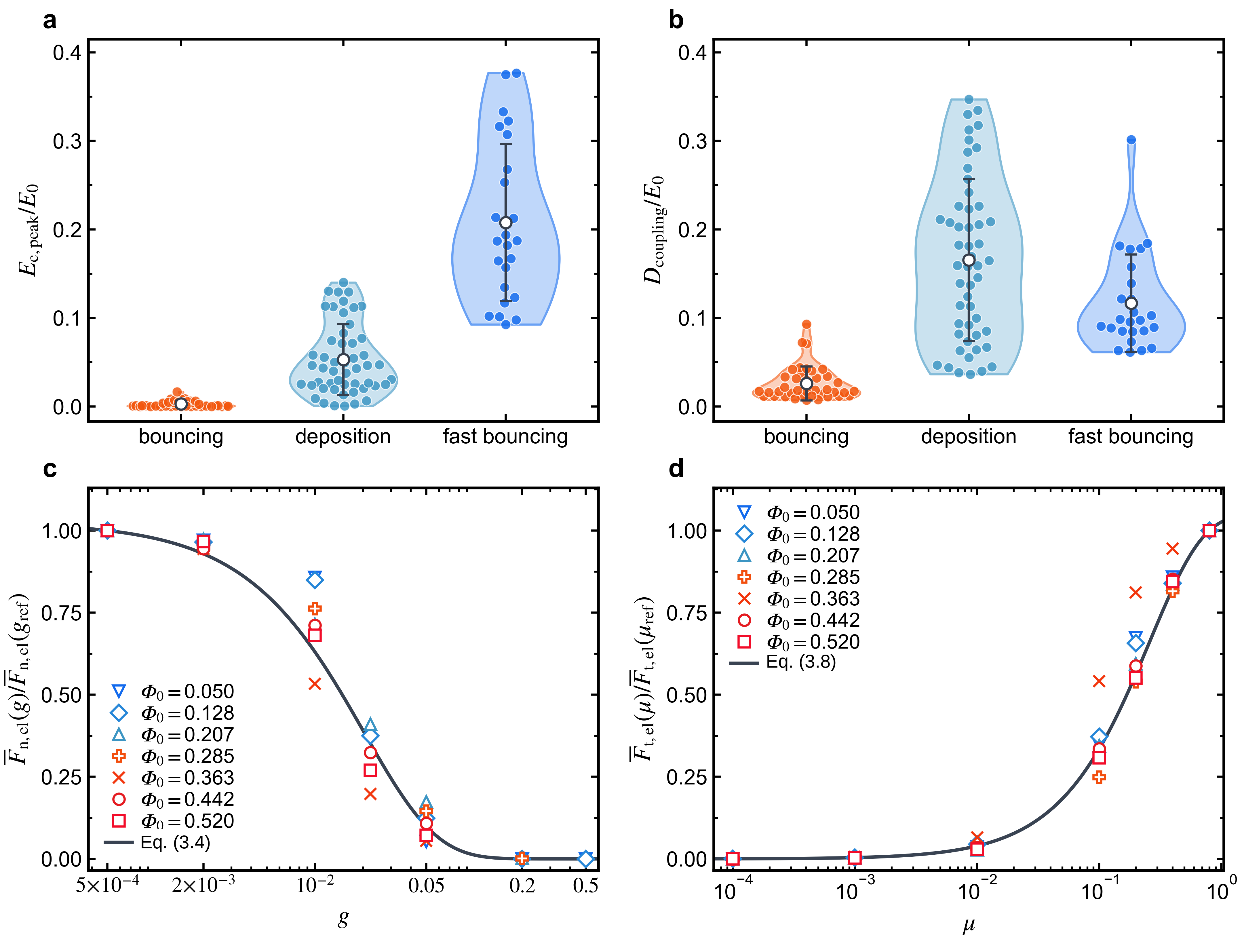}
\caption{{Contact elastic energy, unloading losses and contact force responses. (a)} Peak contact elastic energy \(E_{c,peak}/E_{0}\) and {(b)} mechanical energy loss \(D_{coupling}/E_{0}\) for all cases. Colored points represent individual simulations; violin envelopes show their distributions, and open circles and error bars indicate the mean ± 1 SD. {(c)} Normalized mean normal elastic force \({\overline{F}}_{\mathrm{n,el}}(g)/{\overline{F}}_{\mathrm{n,el}}(g_{ref})\) at \(t_{E}\) versus \(g\), with \(\mu = 0.8\) and \(g_{ref} = 5 \times 10^{- 4}\). {(d)} Normalized mean tangential force \({\overline{F}}_{\mathrm{t,el}}(\mu)/{\overline{F}}_{\mathrm{t,el}}(\mu_{ref})\) at \(t_{E}\) versus \(\mu\), with \(g = 5 \times 10^{- 4}\) and \(\mu_{ref} = 0.8\). Solid curves in {(c)} and {(d)} are (3.4) and (3.8), respectively.}
\label{fig:6}
\end{figure}

As shown in figure 6a, the fast bouncing cases exhibit substantially greater peak contact elastic energy, with a mean \(E_{\text{c,peak}}^{\text{ }}/E_{0}\) of approximately \(0.208\), compared with \(0.053\) for deposition and \(0.003\) for bouncing cases. Meanwhile, the deposition cases generally exhibit greater \(D_{\text{coupling}}^{\text{ }}\) than the fast bouncing cases (figure 6b), indicating greater mechanical energy losses through coupling between the fluid and particles during elastic unloading. These results support the interpretation that fast bouncing is enabled by effective storage of impact kinetic energy at particle contacts, followed by elastic energy release with relatively small losses through coupling. In contrast, lower recoverable elastic energy and greater losses during unloading reduce the energy available for collective upward recoil, favoring deposition. The negligible contact elastic energy in the bouncing cases is consistent with their predominantly inertial capillary response.

To identify the contact mechanics underlying these differences in energy storage, we further examine the normal and tangential force responses at particle contacts. In the contact model with elasticity and friction, normal compression and tangential elastic deformation provide the microscopic basis for energy storage and subsequent release during unloading \citep{Becker2008}. We first investigate how \(g\) affects the mean normal elastic force \(({\overline{F}}_{\mathrm{n,el}})\) at \(t_{E}\). As shown in figure 6c, the mean normal elastic force decreases markedly with increasing \(g\), and this trend persists across different initial solid volume fractions.

To qualitatively describe the relation between elastic force and \(g\), we develop a statistical elastic model that combines the geometry of gap closure with heterogeneous contact compression. For monodisperse particles of diameter \(d\), the initial distance between the centres of nearest neighbours is \(r_{0} = d(1 + g)\). We define the effective compressive strain of a neighbouring pair as \(\varepsilon = (r_0-r)/r_{0}\), where \(r\) is the instantaneous distance between particle centres. Because contact formation requires a threshold strain of \(\varepsilon_{c} = g/(1 + g)\), the normal overlap and corresponding elastic force for an individual neighbouring pair are therefore:

{
\begin{equation}
\delta_{\mathrm{n}} = d(1 + g)\left\lbrack \varepsilon - \varepsilon_{c} \right\rbrack_{\text{+}},\ \ F_{\mathrm{n,el}} = k_{\mathrm{n}}\delta_{\mathrm{n}}\mathord{,}
\label{eq:3.1}
\end{equation}
}

\noindent
where \(\lbrack x\rbrack_{\text{+}} = \max(x,0)\) and \(k_{\mathrm{n}}\) is the normal contact stiffness. To model the gap dependence of the mean normal elastic force, we use a maximum entropy distribution for the effective compressive strain of all particles at \(t_{E}\):

{
\begin{equation}
p(\varepsilon) = \frac{1}{\varepsilon_{*}}\exp\left( - \frac{\varepsilon}{\varepsilon_{*}} \right),\ \ \varepsilon \geq 0.
\label{eq:3.2}
\end{equation}
}

\noindent
Here, \(\varepsilon_{*}\) is the mean of the model distribution. Averaging the linear contact law under this statistical approximation gives the gap dependence of the mean normal elastic force \({\overline{F}}_{\mathrm{n,el}}\) for the particle cluster:

{
\begin{equation}
\begin{aligned}{\overline{F}}_{\mathrm{n,el}} &\propto k_{\mathrm{n}}d(1 + g)\int_{\varepsilon_{c}}^{\infty}{\left( \varepsilon - \varepsilon_{c} \right)p(\varepsilon)\ \,\mathrm{d}\varepsilon}\\ &=k_{\mathrm{n}}d\varepsilon_{*}\underbrace{(1 + g)\exp\left[-\frac{g}{(1 + g)\varepsilon_{*}}\right]}_{G_e(g)}.\end{aligned}
\label{eq:3.3}
\end{equation}
}

\noindent
Using the smallest initial gap \(\left( g_{ref} = 5 \times 10^{- 4} \right)\) as the reference, the normalised \({\overline{F}}_{\mathrm{n,el}}\) is expressed as:

{
\begin{equation}
\frac{{\overline{F}}_{\mathrm{n,el}}(g)}{{\overline{F}}_{\mathrm{n,el}}(g_{\text{ref}})} = \frac{G_{e}(g)}{G_{e}(g_{\text{ref}})}.
\label{eq:3.4}
\end{equation}
}

\noindent
With a fitted scale \(\varepsilon_{*} = 0.020\), our model captures the variation in \({\overline{F}}_{\mathrm{n,el}}(g)\) (figure 6c) across a wide range of \(\Phi_{0}\) and \(g\). The model explains why increasing \(g\) raises the compression threshold required for contact formation and weakens the mean normal elastic force at peak energy storage.

We then examine the effect of the friction coefficient on the mean total tangential contact force \({\overline{F}}_{\mathrm{t,el}}\) at \(t_{E}\). As shown in figure 6d, the mean tangential force increases with \(\mu\) and reaches a saturated value at higher friction coefficients. Theoretically, at low friction coefficients, the Coulomb limit restricts the tangential elastic load that contacts can sustain. As \(\mu\) increases, this constraint relaxes, allowing more contacts to sustain their tangential deformation without reaching the Coulomb limit. Once the tangential response is governed predominantly by the deformation demand, further increases in \(\mu\) have a diminishing effect, producing saturation. For a single contacting particle pair, the trial tangential force \(F_{\mathrm{t,el}}^{\text{trial}}\) is calculated from the tangential spring deformation before applying the Coulomb limit \(\mu F_{\mathrm{n,el}}\). Defining the relative tangential demand as \(q = F_{\mathrm{t,el}}^{\text{trial}}/F_{\mathrm{n,el}}\) for \(F_{\mathrm{n,el}} > 0\), we obtain:

{
\begin{equation}
F_{\mathrm{t,el}} = \min(F_{\mathrm{t,el}}^{\text{trial}},\mu F_{\mathrm{n,el}}) = F_{\mathrm{n,el}}\min(q,\mu).
\label{eq:3.5}
\end{equation}
}

\noindent
To describe the variation in relative tangential demand at the instant of peak contact elastic energy, similar to \(p(\varepsilon)\), we adopt the maximum entropy assumption for the distribution of \(q\):

{
\begin{equation}
p_{w}(q) = \frac{1}{q_{0}}\exp\left( - \frac{q}{q_{0}} \right),\quad\quad q \geq 0.
\label{eq:3.6}
\end{equation}
}

\noindent
Here, \(q_{0}\) is the mean of the relative tangential demand. Averaging (3.5) with this weighted distribution yields the theoretical mean tangential force \({\overline{F}}_{\mathrm{t,el}}\):

{
\begin{equation}
\begin{aligned}
{\overline{F}}_{\mathrm{t,el}} & = {\overline{F}}_{\mathrm{n,el}}^{\text{load}}\int_{0}^{\infty}{\min(q,\mu)p_{w}(q)}\text{d}q \\
\  & = {\overline{F}}_{\mathrm{n,el}}^{\text{load}}\int_{0}^{\mu}{qp_{w}(q)\,\text{d}q} + {\overline{F}}_{\mathrm{n,el}}^{\text{load}}\mu\int_{\mu}^{\infty}{p_{w}(q)\,\text{d}q} \\
\  & = {\overline{F}}_{\mathrm{n,el}}^{\text{load}}q_{0}\left( 1 - e^{- \frac{\mu}{q_{0}}} \right).
\end{aligned}
\label{eq:3.7}
\end{equation}
}

\noindent
Here, \({\overline{F}}_{\mathrm{n,el}}^{\text{load}}\) denotes the mean normal contact load per particle. We assume \(g\) primarily governs normal loading, whereas \(\mu\) primarily governs tangential loading. At fixed \(\Phi_{0}\) and \(g\), \({\overline{F}}_{\mathrm{n,el}}^{\text{load}}\) is therefore taken to be approximately independent of \(\mu\). Normalizing by the reference case \(\mu_{\text{ref}} = 0.8\) yields:

{
\begin{equation}
\frac{{\overline{F}}_{\mathrm{t,el}}(\mu)}{{\overline{F}}_{\mathrm{t,el}}(\mu_{\text{ref}})} = \frac{1 - e^{- \frac{\mu}{q_{0}}}}{1 - e^{- \frac{\mu_{\text{ref}}}{q_{0}}}}.
\label{eq:3.8}
\end{equation}
}

\noindent
With a fitting constant \(q_{0} = 0.26\), this expression captures the overall increase and saturation observed in the simulations (figure 6d).

\subsection{Contact time and criteria for the impact regimes}

\begin{figure}[!htb]
\centering
\includegraphics[width=\linewidth,height=.76\textheight,keepaspectratio]{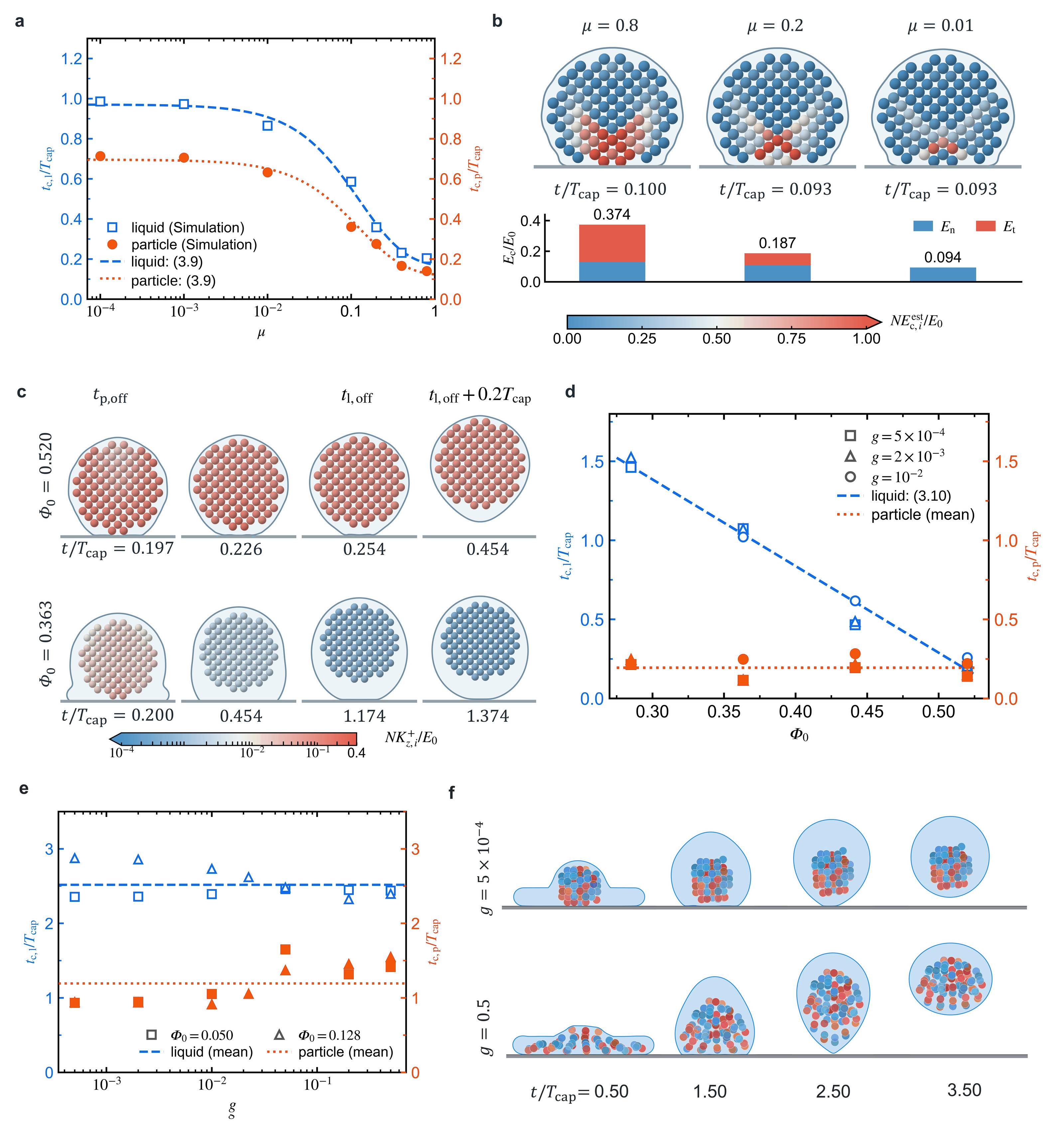}
\caption{{Friction and particle loading control the relative detachment of particles and liquid. (a)} Liquid and particle cluster contact times, \(t_{\mathrm{c,l}}\) and \(t_{\mathrm{c,p}}\), versus \(\mu\) at \(\Phi_{0} = 0.520\) and \(g = 5 \times 10^{- 4}\), with curves given by (3.9). {(b)} Particle configurations show the distribution of elastic energy during cluster compression; the accompanying bars show the normal and tangential contributions to contact elastic energy. {(c)} Detachment sequences at \(\Phi_{0} = 0.520\) and \(\Phi_{0} = 0.363\), with \(g = 5 \times 10^{- 4}\) and \(\mu = 0.8\). Particles are colored by \(NK_{z,i}^{+}/E_{0}\). {(d)} Contact times versus \(\Phi_{0}\) for \(g = 5 \times 10^{- 4},\ 2 \times 10^{- 3}\ \text{and}\ 10^{- 2}\) at \(\mu = 0.8\). {(e)} Contact times versus \(g\) for \(\Phi_{0} = 0.050\ \text{and}\ 0.128\) at \(\mu = 0.8\). {(f)} Bouncing cases at \(\Phi_{0} = 0.128\) and \(\mu = 0.8\) for \(g = 5 \times 10^{- 4}\) and \(g = 0.5\).}
\label{fig:7}
\end{figure}

To connect the contact response to the macroscopic rebound dynamics, we next examine the liquid and particle cluster contact times, \(t_{\mathrm{c,l}}\) and \(t_{\mathrm{c,p}}\), respectively. Both contact times are measured between the first wall contact and final detachment of the corresponding phase. Figure 7a shows the dependence of \(t_{\mathrm{c,l}}\) and \(t_{\mathrm{c,p}}\) on \(\mu\) at \(\Phi_{0} = 0.520\) and \(g = 5 \times 10^{- 4}\). Increasing \(\mu\) from \(10^{- 4}\) to 0.8 reduces \(t_{\mathrm{c,l}}\) from approximately \(0.99T_{\mathrm{cap}}\) to \(0.20T_{\mathrm{cap}}\), and \(t_{\mathrm{c,p}}\) from \(0.71T_{\mathrm{cap}}\) to \(0.14T_{\mathrm{cap}}\). Stronger friction therefore promotes earlier detachment of both phases, with the particle cluster leaving the wall before the liquid. Motivated by the saturating tangential force response in (3.8), we describe this dependence as:

{
\begin{equation}
\frac{t_{\mathrm{c},j}}{T_{\mathrm{cap}}} = C_{j}e^{- B\left\lbrack 1 - e^{- \frac{\mu}{q_{0}}} \right\rbrack},\qquad j=\mathrm{l},\mathrm{p}.
\label{eq:3.9}
\end{equation}
}

\noindent
The factor \(1 - e^{- \mu/q_{0}}\) is shared with (3.8), linking the shortening of contact time to the saturation of tangential loading. Here, \(q_{0} = 0.26\) is retained from the tangential force model (3.8), while \(C_{\text{l}} = 0.97\), \(C_{\text{p}} = 0.695\) and \(B = 1.77\) are fitted constants.

Figure 7b illustrates the associated change in contact elastic energy during compression for \(\mu = 0.8\), 0.2 and 0.01. As shown in the figure, increasing \(\mu\) from 0.01 to 0.2 and 0.8 raises \(E_{c}/E_{0}\) from 0.094 to 0.187 and 0.374, respectively. It can be found that the increase in \(E_{c}/E_{0}\) is mostly due to tangential elastic storage, whereas \(E_{n}/E_{0}\) remains almost unchanged. This difference is consistent with the assumption underlying (3.8) that, at a fixed initial gap, the normal response depends less significantly on \(\mu\) than the tangential response. The qualitative particle energy distributions in figure 7b show that the energy storage is concentrated in the lower part of the cluster, close to the wall. The quantitative energy budget analysis confirms the fact that increasing \(\mu\) raises the Coulomb limit, allowing contacts to sustain greater tangential elastic deformation before sliding. This additional elastic energy can support stronger upward recoil during unloading, consistent with the shorter contact times shown in figure 7a.

We next examine how reducing \(\Phi_{0}\) affects particle and liquid detachment. Figure 7c compares \(\Phi_{0} = 0.520\) and 0.363 at \(g = 5 \times 10^{- 4}\) and \(\mu = 0.8\), with particles colored by normalised upward particle kinetic energy (\(NK_{z\text{,}i}^{+}/E_{0}\), where \(N\) is the particle number and \(K_{z\text{,}i}^{+}\) is the kinetic energy of an individual particle associated with upward motion). It can be found that the particles leave the wall at nearly the same instant (\(t_{\text{p},\text{off}}/T_{\mathrm{cap}} \approx 0.20\)) for both cases, whereas \(t_{l,\text{off}}\) increases from \(0.254T_{\mathrm{cap}}\) to \(1.174T_{\mathrm{cap}}\) as \(\Phi_{0}\) decreases. Qualitatively, at the lower solid volume fraction, the particle cluster travels farther upwards within the liquid before the entire droplet lifts off. Its upward kinetic energy is lower at particle detachment and decreases further while the liquid continues to deform and retract. This decline is consistent with energy transfer to the surrounding liquid and dissipative losses during the prolonged interval between particle and liquid detachment.

Figure 7d shows \(t_{\mathrm{c,p}}\) and \(t_{\mathrm{c,l}}\) at \(\mu = 0.8\) for cases with \(g = 5 \times 10^{- 4}\), \(2 \times 10^{- 3}\) and \(10^{- 2}\). The particle contact time shows weak dependence on \(\Phi_{0}\), with a mean of approximately \(0.195T_{\mathrm{cap}}\). By contrast, the liquid contact time decreases strongly with increasing \(\Phi_{0}\). The liquid contact times are described by the empirical linear relation:

{
\begin{equation}
\frac{t_{\mathrm{c,l}}}{T_{\mathrm{cap}}} \simeq a_{\Phi}(\Phi_{\text{ref}} - \Phi_{0}) + 0.179.
\label{eq:3.10}
\end{equation}
}

\noindent
Here, \(\Phi_{\text{ref}} = 0.520\) is the largest initial solid volume fraction considered in this study, and \(a_{\Phi} = 5.48\) is a fitted slope. The intercept 0.179 is obtained from (3.9) at \(\mu = 0.8\).

We then consider contact times in the bouncing regime. Figure 7e shows \(t_{\mathrm{c,p}}\) and \(t_{\mathrm{c,l}}\) for \(\Phi_{0} = 0.050\) and 0.128 at different \(g\). It can be found that both \(t_{\mathrm{c,p}}\) and \(t_{\mathrm{c,l}}\) are relatively insensitive to \(g\) and \(\Phi_{0}\). For the tested gaps, \(t_{\mathrm{c,l}}/T_{\mathrm{cap}}\) lies between 2.32 and 2.88, with a mean of 2.52. These values are close to the classical inertial capillary contact time of approximately \(2.6T_{\mathrm{cap}}\) \citep{Richard2002,Bird2013}. The normalised particle contact times \(t_{\mathrm{c,p}}/T_{\mathrm{cap}}\) range from 0.91 to 1.65, with a mean of 1.19. Figure 7f illustrates the transient evolution of particles and liquid. As expected, the particles remain clustered at the smaller initial gap (\(g = 5 \times 10^{- 4}\)) but become dispersed within the liquid at the larger gap (\(g = 0.5\)). In both cases, particle motion is governed by liquid spreading and capillary retraction. These observations are consistent with the negligible contact elastic energy in the bouncing cases (figure 6a) and indicate that liquid deformation and capillary recoil govern the overall detachment, while the particles are carried by the liquid. 

Combining (3.9) and (3.10), we obtain an expression for the liquid contact time in the fast bouncing regime:

{
\begin{equation}
\frac{t_{\mathrm{c,l}}}{T_{\mathrm{cap}}} = 5.48\left( \Phi_{\text{ref}} - \Phi_{0} \right) + 0.97e^{- 1.77\ \left\lbrack 1 - e^{- \frac{\mu}{0.26}} \right\rbrack}.
\label{eq:3.11}
\end{equation}
}

\noindent
Figure 8a compares this expression with the resolved liquid contact times of the fast bouncing FCC cases at \(g = 5 \times 10^{- 4}\), \(2 \times 10^{- 3}\) and \(10^{- 2}\). The agreement shows that the combined relation captures the main contact time variation with \(\Phi_{\text{0}}\) and \(\mu\) within this range of small gaps.

\begin{figure}[!htb]
\centering
\includegraphics[width=\linewidth,height=.76\textheight,keepaspectratio]{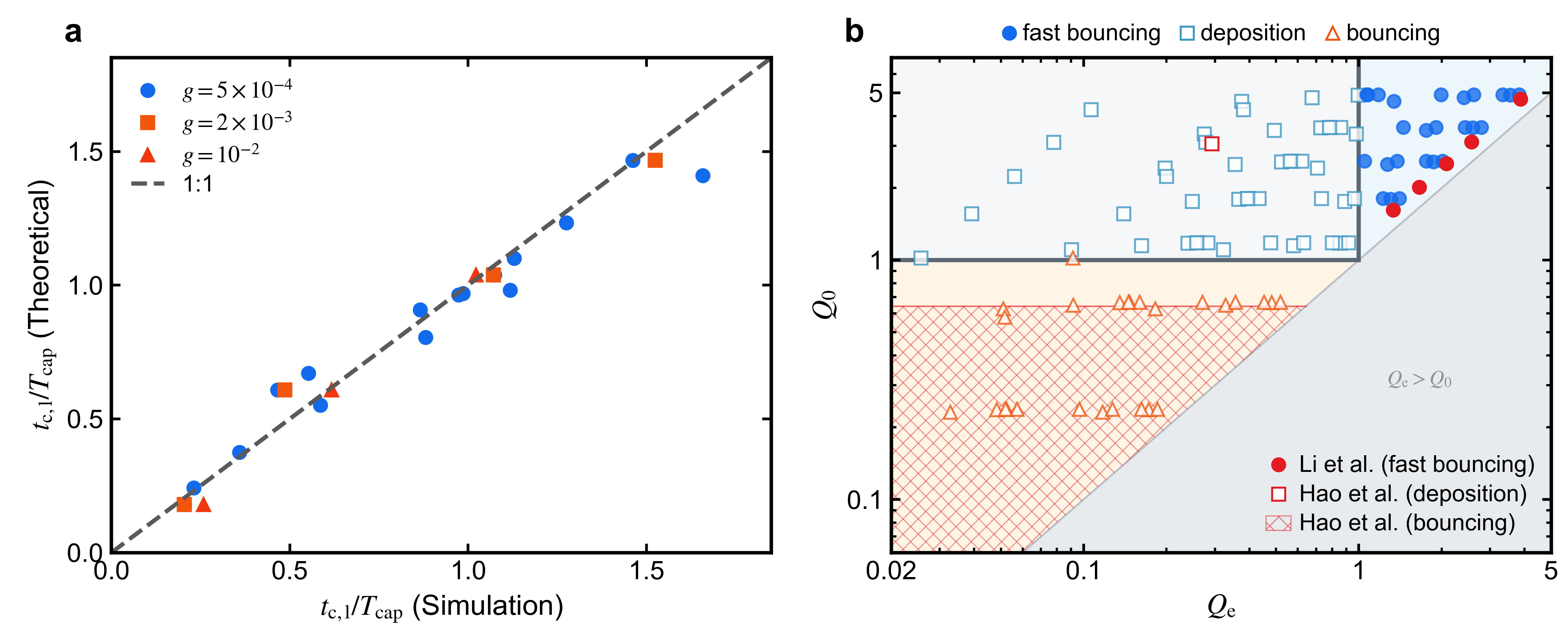}
\caption{{Contact time relation and impact regime map for FCC particle arrangements. (a)} Comparison of liquid contact times from (3.11) with simulations for \(g = 5 \times 10^{- 4},\ 2 \times 10^{- 3}\ \text{and}\ 10^{- 2}\). {(b)} Regime map of impact outcomes in terms of the index of particle interactions \(Q_{0}\) and index of elastic recovery \(Q_{e}\) defined in (3.12). Blue circles, light blue squares and open orange triangles denote fast bouncing, deposition and bouncing, respectively. The lines \(Q_{0} = 1\) and \(Q_{e} = 1\) separate the predicted regimes; background shading indicates these regions. Gray shading marks \(Q_{e} > Q_{0}\), which is inaccessible within the investigated parameter range. Red circles show the fast bouncing droplets from the experiments of \citet{Li2024}. The red square denotes the deposition case from the experiments of \citet{Hao2016}, and the red crosshatched area denotes the range \(Q_{0} \leq 0.643\) corresponding to bouncing cases from the same work \citep{Hao2016}.}
\label{fig:8}
\end{figure}

The normal and tangential contact responses derived above also provide a basis for distinguishing the three impact regimes. Once particle interactions substantially alter the liquid motion, the outcome reflects the competition between elastic recovery and mechanical energy loss during unloading (figure 6). We then introduce two dimensionless indices:

{
\begin{equation}
\begin{aligned}
Q_{\text{0}} &= \frac{A_{\text{O}}\xi}{(1 + g)^{3}}, \\
Q_{\text{e}} &= \xi G_{\text{e}}(g)\left\lbrack 1 + C_{\text{F}}\left( 1 - e^{- \frac{\mu}{q_{0}}} \right) \right\rbrack.
\end{aligned}
\label{eq:3.12}
\end{equation}
}

\noindent
Here, \(\xi = \rho_{\text{p}}\Phi_{0}/\lbrack\rho_{\text{l}}\left( 1 - \Phi_{0} \right)\rbrack\) is the initial ratio of particle mass to liquid mass, where \(\rho_{\text{p}}\) is the particle density. \(Q_{\text{0}}\) combines this mass loading \(\xi\) with the geometric factor \({(d/r_{0})}^{3} = {(1 + g)}^{- 3}\) to characterize how particles hinder liquid spreading and retraction. This hindrance effect increases with particle loading and decreases with initial gap. From an energy perspective, particle hindrance is associated with the mechanical energy loss shown in figure 6b. \(Q_{\text{e}}\) characterises the capacity of the particle cluster to sustain elastic loading and drive collective recoil. The term \(G_{\text{e}}(g)\) from (3.3) is introduced to describe the normal response. The term in square brackets combines the normal and tangential contributions, where \(C_{F}\ (1 - e^{- \mu/q_{0}})\) gives the saturating tangential response as described in (3.7), and the unit term retains the normal contribution. The parameters \(\varepsilon_{*} = 0.020\) and \(q_{\text{0}} = 0.26\) are retained from these contact force models. The constants \(A_{\text{O}} = 4.5\) and \(C_{\text{F}} = 2.7\) are fitted parameters chosen so that \(Q_{\text{0}} = 1\) marks substantial particle hindrance and \(Q_{\text{e}} = 1\) marks the threshold for fast bouncing.

As shown in figure 8b, the three observed regimes are separated by the criteria \(Q_{\text{0}} = 1\) and \(Q_{\text{e}} = 1\). For \(Q_{\text{0}} < 1\), particle interactions have a limited influence on the overall droplet recoil and droplet motion is governed by liquid spreading and capillary retraction, so that the droplet exhibits bouncing. For \(Q_{\text{0}} \geq 1\) and \(Q_{\text{e}} < 1\), particle interactions impede liquid recovery, while contact elasticity provides insufficient upward recoil, resulting in deposition. When \(Q_{\text{e}} \geq 1\), elastic energy stored at particle contacts drives rapid collective recoil and fast bouncing of the droplet. As shown in figure 8b, our proposed criteria agree well with the simulated regime distribution. In addition, we plot the impact outcomes reported in previous studies in figure 8b. The red crosshatched area represents the bouncing regime from the experiments of \citet{Hao2016}, in which the particle mass fractions are up to 12.5\% (corresponding to \(Q_{0} \leq 0.643\)). The red square denotes the deposition case at \(\Phi_{0} = 0.303\). For both cases, we assume \(\mu = 1\) and a uniform particle distribution. We also plot the fast bouncing cases from the experiments of \citet{Li2024} on compound droplets containing a single particle. Here, we treat a single particle as the equivalent limit \(g = 0\) and \(\mu \rightarrow \infty\). Our proposed criteria also successfully describe the bouncing behaviours observed in these previous experiments. It should be pointed out that the present study focuses on impacts at moderate Weber numbers. At higher impact velocity, previous studies have reported arrested spreading and shear jamming \citep{Shah2022,Boyer2016}. How these effects modify the present regime boundaries remains to be examined in future work. The gray shaded region (\(Q_{\text{e}} > Q_{0}\)) corresponds to elastic recovery exceeding hindrance caused by particles on the present dimensionless scales. Accessing this region requires a sufficiently strong elastic contact response relative to the geometric interaction contribution, such that \(G_{\text{e}}(g){(1 + g)}^{3}\lbrack 1 + C_{\text{F}}(1 - e^{- \mu/q_{0}})\rbrack > A_{\text{O}}\). This condition cannot be met within the \(\Phi_{0}\) and \(g\) ranges investigated in this study. Figures 8a and 8b demonstrate that \(\Phi_{\text{0}}\), \(g\) and \(\mu\) can be adjusted to control droplet contact time and retention, including contact times well below the inertial capillary reference and deposition on nonwetting surfaces. The ability to select between rebound and deposition may facilitate control of droplet retention in suspension coating and material deposition.

\subsection{Particle arrangement and collective recoil}

Finally, we extend the investigation from FCC to other particle arrangements to examine how the initial particle configuration affects droplet impact. We compare ten ordered, twinned, aperiodic and disordered arrangements at the same \(\Phi_{0} = 0.520\), \(g = 5 \times 10^{- 4}\), \(\mu = 0.8\) and \(V_{0} = 1\ \text{m }\text{s}^{- 1}\), using the same particle number, size and contact angle. These configurations nevertheless exhibit markedly different particle recoil and droplet outcomes (figure S2). Besides, we find that different configurations store different amounts of elastic energy (as listed in Table S1), and greater elastic energy storage does not necessarily produce stronger recoil. This indicates that particle arrangement affects elastic energy storage and mechanical energy loss in ways not captured by the dependence on \(\Phi_{0}\), \(g\) and \(\mu\) in (3.12). Following figure 7b, we first plot the contact elastic energy during compression in figure 9a. The FCC droplet exhibits fast bouncing after impingement. In contrast, the SSP case exhibits nonuniform contact energy storage during compression and subsequently undergoes deposition. As discussed above, compression at particle contacts stores elastic energy and can therefore be represented by a spring. On the other hand, mechanical energy losses associated with interactions between particles and liquid reduce the energy available for recovery and can be represented by a damper. Inspired by previous modeling of suspension impact, we introduce an effective spring and damper model for the dynamics of the particle cluster \citep{Pradipto2021}:

{
\begin{equation}
M_{\text{p}}\frac{\text{d}^{2}x}{\text{d}t^{2}} + C\frac{\text{d}x}{\text{d}t} + Kx = 0.
\label{eq:3.13}
\end{equation}
}

\noindent
Here, \(M_{\text{p}}\) is the total particle mass and \(x\) is the displacement of the particle centre of mass from an effective equilibrium position. The effective stiffness \(K\) describes the collective elastic restoring response, while the damping coefficient \(C\) represents mechanical energy losses associated with interactions between particles and liquid.

\begin{figure}[!htb]
\centering
\includegraphics[width=\linewidth,height=.76\textheight,keepaspectratio]{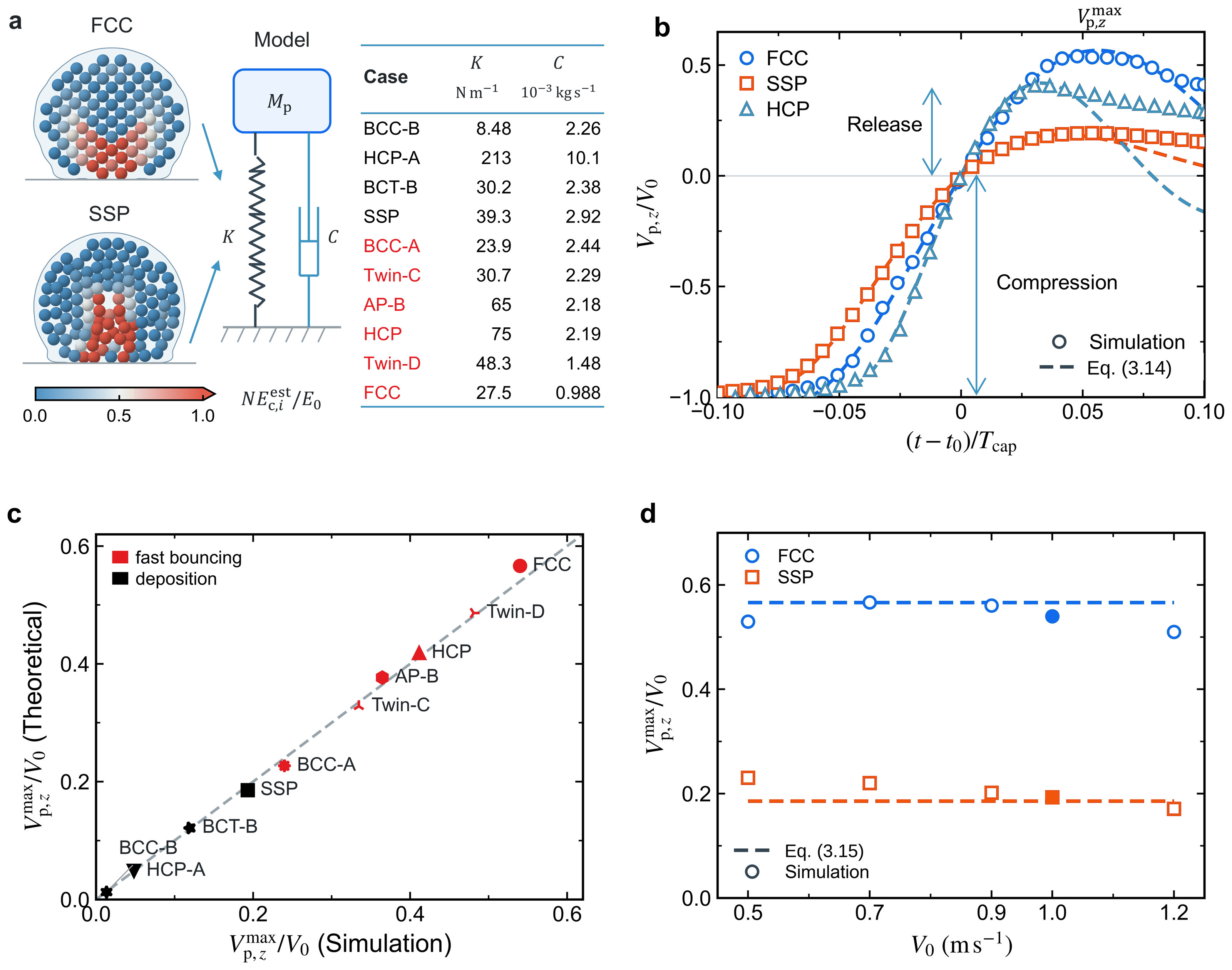}
\caption{{An effective spring and damper model describes how particle recoil depends on configuration. (a)} Contact elastic energy maps near peak storage for FCC and SSP, and a schematic of the spring and damper model. The table lists \(K\) and \(C\) for ten configurations. {(b)} Vertical velocity of the particle centre of mass \(V_{p,z}/V_{0}\) for FCC, SSP and HCP: symbols are simulations and dashed curves show (3.14). {(c)} Comparison of the maximum upward velocity of the particle centre of mass \(V_{p,z}^{\max}/V_{0}\), from (3.15) with simulation results. Symbols distinguish configurations; red and black denote fast bouncing and deposition cases. (d) \(V_{p,z}^{\max}/V_{0}\) versus \(V_{0}\) for FCC and SSP at five speeds spanning \(V_{0} = 0.5 - 1.2\ m\ s^{- 1}\). Dashed lines retain \(K\), \(C\) and \(a_{0}\) from the reference cases.}
\label{fig:9}
\end{figure}

Figure 9b shows the transient evolution of the mean vertical particle velocity \(V_{\text{p},z}\) for FCC, SSP and HCP. Negative \(V_{\text{p},z}\) before \(t_{\text{0}}\) describes downward motion of the particle cluster during compression, and the subsequent increase from zero to \(V_{\text{p},z}^{\text{max}}\) describes the development of upward recoil during unloading. We set \(t_{\text{0}}\) to the first postimpact crossing of \(V_{\text{p},z} = 0\) from negative to positive velocity, which marks the lowest position of the particle centre of mass. For each configuration, a single constant pair \(K,C\) is obtained by directly fitting the native velocity of the particle centre of mass over a short interval around \(t_{\text{0}}\) (\(- 0.05 \leq (t - t_{\text{0}})/T_{\mathrm{cap}} \leq 0.05\)). The fitted \(K,C\) values for all configurations tested in this work are listed in figure 9a. The comparison in figure 9b shows that the model captures the collective particle motion. The larger discrepancies after the velocity peak may reflect changes in hydrodynamic dissipation associated with relative motion between particles and liquid and liquid deformation, which are not fully represented by a single constant damping coefficient. Comparisons of the model with the simulated velocity evolution for all ten configurations, together with their initial particle arrangements, are shown in figure S3.

Using this spring and damper model, we can estimate the maximum upward value of \(V_{\text{p},z}\) during rebound. Defining \(\tau = (t - t_{\text{0}})/T_{\mathrm{cap}}\), \(v = V_{\text{p},z}/V_{0}\), \(\kappa = K{T_{\mathrm{cap}}}^{2}/M_{\text{p}}\) and \(\gamma = CT_{\mathrm{cap}}/M_{\text{p}}\), the underdamped solution is:

{
\begin{equation}
\begin{aligned}
v(\tau) &= \frac{a_{0}}{\omega}e^{- \frac{\gamma\tau}{2}}\ \sin(\omega\tau), \\
\omega^{2} &= \kappa - \frac{\gamma^{2}}{4}.
\end{aligned}
\label{eq:3.14}
\end{equation}
}

\noindent
The initial conditions are \(v(0) = 0\) and \(a_{0} = v'(0)\). The corresponding model peak is obtained from:

{
\begin{equation}
\begin{aligned}
\tau_{\text{max}} &= \frac{1}{\omega}\arctan\left( \frac{2\omega}{\gamma} \right), \\
\frac{V_{\text{p,}z}^{\text{max}}}{V_{0}} &= v\left( \tau_{\text{max}} \right).
\end{aligned}
\label{eq:3.15}
\end{equation}
}

\noindent
Figure 9c compares the peak velocities across the ten configurations. The proposed model captures the broad range of \(V_{\text{p},z}^{\text{max}}\) across the tested configurations and distinguishes their rebound outcomes. Under the present impact conditions, the deposition cases have \(V_{\text{p},z}^{\text{max}}/V_{0} \lesssim 0.19\), whereas the fast-bouncing cases have \(V_{\text{p},z}^{\text{max}}/V_{0} \gtrsim 0.24\).

Finally, we examine whether the model can describe rebound at other impact velocities without refitting its parameters. For FCC and SSP, we retain \(K\), \(C\) and the normalised initial acceleration \(a_{0}\) from the \(V_{0} = 1\ \text{m }\text{s}^{- 1}\) case and compare the model with simulations at \(V_{0} = 0.5 - 1.2\ \text{m }\text{s}^{- 1}\) (figure 9d). Representative FCC impact sequences at different \(V_{0}\) are shown in figure S4. With these quantities fixed, the linear model gives \(V_{\text{p},z}^{\text{max}}/V_{0} \approx 0.566\) for FCC and 0.186 for SSP. In the simulations, \(V_{\text{p},z}^{\text{max}}/V_{0}\) is approximately 0.51 to 0.57 and 0.17 to 0.23 for FCC and SSP, respectively, which agree well with the predictions of (3.15) for both configurations. It should be noted that the rebound criteria in (3.12) are based on the normal and tangential contact responses, which also provide a physical basis for the proposed spring and damper model. Combining the spring and damper model for different particle configurations with (3.12) may therefore offer a route towards a general framework for predicting impact outcomes. However, validating this framework would require extensive impact data for configurations beyond FCC across a broad range of \(\Phi_{0}\), \(g\) and \(\mu\). Such validation lies beyond the scope of the present study and warrants systematic investigation in future work.

\section{Discussion and conclusions}

In this study, we systematically investigate the impact dynamics of suspension droplets containing solid particles on a nonwetting wall. By varying the initial solid volume fraction \(\Phi_{0}\), initial particle cluster gap \(g\) and contact friction coefficient \(\mu\), we observed three distinct impact outcomes: bouncing, fast bouncing and deposition. For the fast bouncing cases, the droplet achieves a liquid contact time as low as \(0.20T_{\mathrm{cap}}\), which is more than an order of magnitude shorter than the classical inertial capillary contact time. For the deposition case, the droplet stays in contact with and remains deposited on a wall with a contact angle of \(150^{\circ}\) after impact.

Some previous studies have reported similar rebound outcomes, such as rebound in dense suspension droplets \citep{Schaarsberg2016}, ultrafast rebound of droplets containing a single particle \citep{Li2024} and impact arrest in concentrated suspensions \citep{Bertola2015}. However, how interactions between particles and liquid affect contact energy storage and the transitions between different impact outcomes had remained unclear. Recent work by \citet{Tang2026} on switching liquid--liquid compound drops from deposition to rebound suggests that droplet impact outcomes can be determined by reshaping the balance between viscous dissipation and elastic recovery. However, given the distinct mechanical properties of solid particles, how initial particle gaps and contact friction jointly affect these energy conversion pathways in suspension droplets remained unclear.

We quantify how normal contact compression and tangential elastic deformation store impact energy, and how its subsequent release competes with mechanical energy loss during collective recoil. Our proposed quantitative models of normal and tangential contact responses are linked to the liquid contact time relation, and together they provide the basis for the criteria distinguishing the three impact regimes. Combining these with a spring and damper model for various particle packing configurations establishes a unified mechanical framework linking particle interactions, energy conversion and droplet impact outcomes. This framework may guide the formulation of suspension inks for nanomanufacturing \citep{Modak2020} and improve control over printed deposits on nonwetting substrates. Control over rebound may also inform droplet based dust removal from photovoltaic panels \citep{Lo2026} and rapid droplet shedding to limit ice accretion on aircraft \citep{Li2024}.

\section*{Data and code availability}

The data and code generated in this study are available from the lead contact upon reasonable request.

\section*{Acknowledgements}

Support from National Natural Science Foundation of China~(No.~12502317), National Key R\&D Program of China (Grant No. 2022YFF0503501), and the UK Engineering and Physical Sciences Research Council under the project ``UK Consortium on Mesoscale Engineering Sciences (UKCOMES)'' (Grant No. EP/X035875/1) is gratefully acknowledged.

\section*{Declaration of interests}

{
The authors report no conflict of interest.
\par}

\FloatBarrier
{
\bibliographystyle{jfm}
\bibliography{references}
}
\end{document}